\ifdefined\pdfminorversion\pdfminorversion=7\relax\fi
\documentclass[letterpaper,10pt,conference]{ieeeconf}
\IEEEoverridecommandlockouts   
\usepackage{graphicx}
\usepackage{tikz}
\usepackage{algorithm}
\usepackage{algpseudocode}
\usepackage{amsmath}
\usepackage{amssymb}
\usepackage{booktabs}
\usepackage{array}
\usepackage{multirow}
\usepackage{xspace}
\usepackage{xcolor}
\let\labelindent\relax  
\usepackage{enumitem}
\usepackage{siunitx}
\newcommand{\sys}{\mbox{\textsc{CueKernel}}\xspace}
\newcommand{\rev}[1]{#1}
\newcommand{\Jian}[1]{#1}

\makeatletter
\DeclareRobustCommand\onedot{\futurelet\@let@token\@onedot}
\def\@onedot{\ifx\@let@token.\else.\null\fi\xspace}

\def\etal{\emph{et al}\onedot}
\makeatother

\newcommand{\mw}{MiniWorld\xspace}

\newcommand{\uranus}{Uranus\xspace}
\newcommand{\dojo}{DreamDojo\xspace}

\newcommand{\us}{\,\textmu s\xspace}
\newcommand{\ms}{\,ms\xspace}

\setlist{nosep, leftmargin=*}

\usepackage{cite}
\usepackage{url}
\usepackage[hidelinks]{hyperref}
\usepackage[capitalize]{cleveref}
\crefname{section}{Sec.}{Secs.}
\Crefname{section}{Section}{Sections}
\crefname{figure}{Fig.}{Figs.}
\Crefname{figure}{Figure}{Figures}
\crefname{table}{Table}{Tables}
\crefname{equation}{Eq.}{Eqs.}

\title{\LARGE\bfseries CueKernel: Ahead-of-Time Scheduling for Real-Time Action-Conditioned World Models}

\author{Yangming Zhang, Jian Xu, Miao Yin$^{\dagger}$
\\Department of Computer Science and Engineering, University of Texas at Arlington\\
{\tt\small \{yangming.zhang, jian.xu, miao.yin\}@uta.edu}
\thanks{$^{\dagger}$Corresponding author.}
}

\begin{document}
\maketitle
\thispagestyle{empty}
\pagestyle{empty}
\suppressfloats[t]

\begin{abstract}
World models predict how an environment evolves under different actions, enabling planning, policy learning, and evaluation in simulation.
Interactive applications require world models to generate new observations with low latency as actions arrive.
Causal video world models process few new latent tokens per denoising pass, so individual operators expose little parallelism and waits at operator boundaries become significant.
\rev{The tensor shapes and dependencies of each pass are known before rollout and repeat across chunks.}
We present \sys, a persistent GPU megakernel that plans the whole denoising pass ahead of time.
\sys defers normalization scaling to the projections that consume it and schedules frame conditioning alongside independent tasks. For each candidate number of streaming multiprocessors (SMs), it partitions attention and builds worker queues for the full forward pass. \rev{We replay these queues to predict denoising time and identify candidate SM budgets for a target frame rate.}
\rev{On an H100, \sys speeds up denoising and cache updates by 1.30--1.37$\times$ over \texttt{torch.compile} across three world-model families.
In ten-minute tests with three-camera \mw, \sys sustains 15\,FPS with 42\% fewer SMs than \texttt{torch.compile} (56 instead of 96).}
\rev{Across seven H100 workloads, queue replay reduces the mean worst-case error in predicting denoising time by 45.9\% relative to a stage-based wave model with the same hardware calibration.}
\rev{In closed-loop trials with the $\pi_{0.5}$ robot policy and \uranus, \sys simulates 15.2\,s of interaction in 14.08\,s and increases throughput from 198 to 256 rollouts per GPU-hour compared with \texttt{torch.compile}.}
\end{abstract}

\section{Introduction}
\label{sec:intro}

\begin{figure}[t]
  \centering
  \includegraphics[width=\columnwidth]{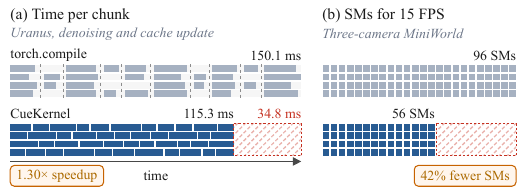}
  \caption{\rev{\sys and \texttt{torch.compile} on an H100. (a) Four \uranus denoising steps and one cache update take 115.3\ms per chunk with \sys, a $1.30\times$ speedup. Task layouts are schematic. (b) Fewest SMs tested that sustained 15\,FPS on three-camera \mw for ten minutes without a missed deadline.}}
  \label{fig:teaser}
\end{figure}

\begin{figure}[t]
  \centering
  \includegraphics[width=\columnwidth]{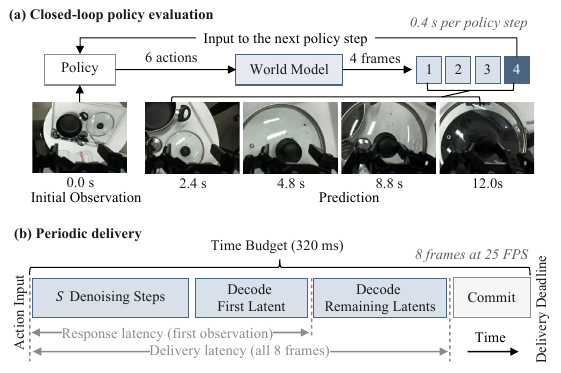}
  \caption{\rev{\textbf{Closed-loop feedback and periodic delivery.} (a) The initial DROID observation~\cite{khazatsky2024droid} (left) and four predicted wrist views from a \uranus rollout show the robot moving a bowl toward the sink. (b) \mw delivers the first observation before the entire chunk is ready. Stage durations are schematic.}}
  \label{fig:latency}
\end{figure}

\rev{World models help robots plan and learn by predicting the consequences of their actions~\cite{hafner2025dreamerv3}.
In closed-loop evaluation, a video world model serves as an interactive simulator~\cite{yang2024unisim,gao2026dreamdojo}.
As the robot moves a bowl toward the sink in \cref{fig:latency}a, the policy uses simulated camera views to choose its next actions.}

\rev{A high frame rate can still leave the policy waiting.
At 25 frames per second (FPS), the simulator has 320\ms to deliver eight frames. If they arrive together at the deadline, the policy waits nearly a third of a second for its first observation (\cref{fig:latency}b).
\emph{How can a world model return observations quickly enough for real-time interaction with a robot policy?}}

\rev{Before returning an observation, a causal video diffusion model repeatedly denoises a few new frames while attending to a long visual history~\cite{chen2024diffusionforcing,yin2025causvid,huang2025selfforcing}.
Many operations on the new frames are too small to keep the GPU busy.
Running them in sequence also introduces unnecessary waits.
A projection, for example, could process the first rows of a tensor while the preceding operation finishes the rest.
Fusion removes some waits between neighboring operations~\cite{ansel2024pytorch2}.
Dividing operations into smaller tasks lets GPU workers overlap independent work across the entire pass~\cite{ma2020rammer,spector2025nobubbles,cheng2026mpk}.}

\rev{The optimal division of work depends on the available GPU resources.
Splitting attention over the visual history lets more workers run in parallel.
With fewer workers, extra splits can add merge costs without increasing parallelism.
On three-camera \mw, we compared two schedules at each reduced GPU allocation.
With a full history window, keeping the full GPU's attention splits increased median busy time per chunk by 31--73\% compared with replanning for the available workers (\cref{sec:ablation}).}

\rev{Our key observation is that we can plan the computation before we know the robot's actions.
The camera layout and chunk size fix the number of new tokens, and the visual history grows predictably until the window fills.
From then on, the same tensor shapes and dependencies recur as the scene changes.}

\rev{We introduce \sys, a persistent GPU megakernel for causal world models.
For each allocation of streaming multiprocessors (SMs), \sys prepares a schedule for the entire denoising pass and reuses it whenever the same shape recurs.
Replaying these schedules lets us estimate how many SMs the simulator needs to sustain a target frame rate.}

\rev{On an H100, \sys speeds up denoising and cache updates by 1.30--1.37$\times$ over \texttt{torch.compile} across three world-model families (\cref{fig:teaser}a, \cref{tab:main}).
On three-camera \mw at 25\,FPS, median first-observation latency is 224.7\ms with a full history window (\cref{sec:delivery}).
At 15\,FPS, \sys uses 42\% fewer SMs than \texttt{torch.compile} (\cref{fig:teaser}b).
With $\pi_{0.5}$ and \uranus, \sys completes all 18 timed rollouts faster than real time, reducing the median duration from 18.17 to 14.08\,s for 15.2\,s of interaction (\cref{sec:closed-loop}).}

We make three contributions.
\begin{enumerate}
  \item \rev{\textbf{Algebraic graph rewriting.} We jointly rewrite normalization and frame conditioning so the next projection can start before normalization finishes. It combines partial statistics and computes the frame-dependent shift without a separate reduction task (\cref{sec:task,sec:ablation}).}
  \item \rev{\textbf{Whole-forward static scheduling.} For each SM budget, we partition attention and assign tasks to workers to minimize forward-pass completion time, accounting for dependencies and merge costs (\cref{sec:sched,sec:ablation}).}
  \item \rev{\textbf{Schedule-based resource selection.} We replay worker schedules with measured task costs to predict denoising time across SM allocations. Adding decoding and other pipeline costs lets us identify candidate allocations for a target frame rate (\cref{sec:predict,sec:prediction-eval}).}
\end{enumerate}

\begin{figure*}[t]
  \centering
  \includegraphics[width=\textwidth]{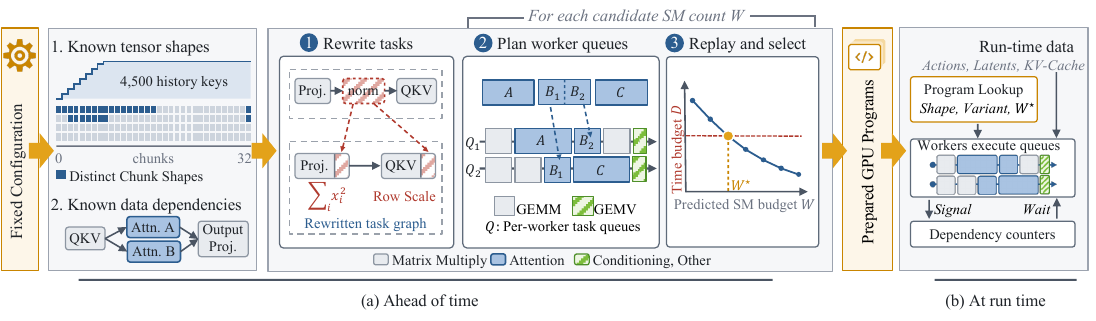}
  \caption{\rev{\textbf{\sys overview.} (a) A 257-frame \mw rollout with merged commits uses 27 shapes for 133 forwards. \sys rewrites the task graph, plans worker queues and replays them to select an SM budget. The curve is schematic. (b) Workers execute the selected queues and synchronize through counters.}}
  \label{fig:overview}
\end{figure*}

\section{Related Work}
\label{sec:related}

\subsection{Causal World Models}
Action-conditioned video models turn visual prediction into controllable simulation.
UniSim learns the visual consequences of high-level instructions and low-level actions from diverse data~\cite{yang2024unisim}.
Vid2World adapts pretrained video diffusion models for this purpose through causal generation and per-frame action conditioning~\cite{huang2025vid2world}.
These approaches connect video generation to interaction, where new actions must influence future predictions as a rollout unfolds.

Causal diffusion supports incremental generation, while efficient and stable rollouts also require suitable training objectives.
Diffusion Forcing trains with independent noise levels across a sequence, allowing past and future tokens to occupy different denoising stages~\cite{chen2024diffusionforcing}.
CausVid distills a bidirectional video model into a few-step autoregressive generator with KV caching~\cite{yin2025causvid}.
Self Forcing further addresses the mismatch between training on ground-truth history and generating from the model's own predictions~\cite{huang2025selfforcing}.

Sustained interaction also requires managing visual history and incorporating changing controls.
LongLive combines bounded attention with a frame sink and refreshes its KV cache when prompts change~\cite{yang2025longlive}.
For action-driven interaction, Matrix-Game~2.0 couples few-step causal generation with keyboard and mouse controls~\cite{he2025matrixgame2}; DreamDojo adapts human-video priors to robot prediction and distills a causal interactive student~\cite{gao2026dreamdojo}.
WorldGym evaluates robot policies through rollouts in an action-conditioned video model~\cite{quevedo2025worldgym}.
\sys focuses on causal diffusion models that repeatedly denoise short chunks and update a history cache.

\subsection{Inference Acceleration}
One line of work reduces the computation required by diffusion sampling.
Distribution Matching Distillation trains a one-step generator~\cite{yin2024dmd}, while feature caching reuses computation across denoising steps.
DeepCache reuses high-level U-Net features~\cite{ma2024deepcache}; TeaCache extends this direction to video diffusion with input-dependent estimates of output changes~\cite{liu2025teacache}.
SVDQuant reduces arithmetic precision, combining a low-rank branch with 4-bit computation and fused execution~\cite{li2025svdquant}.

Execution systems optimize operator implementations, fusion boundaries and task scheduling.
Within attention, FlashAttention-3 overlaps data movement, matrix multiplication and softmax~\cite{shah2024flashattention3}.
Across operators, \texttt{torch.compile} captures computation graphs for fusion and code generation~\cite{ansel2024pytorch2}.
EVT compiles GEMM epilogues into CUTLASS kernels~\cite{chen2024evt,cutlass}.
FlashNorm defers RMS scaling until after the projection~\cite{graef2024flashnorm}, and Lazy Pre-Norm accumulates the sum of squares during the matrix multiplication~\cite{zhou2026normalization}.
CODA rewrites Transformer blocks for training as GEMM-epilogue programs and uses an auxiliary kernel to combine partial sums for RMSNorm~\cite{guo2026coda}.
\sys combines these sums in the consuming projection and computes the frame-dependent shift in the same matrix multiplication.
Finer execution units enable scheduling beyond operator boundaries: Rammer statically coordinates tasks within and across operators~\cite{ma2020rammer}, and PipeThreader constructs software pipelines across specialized GPU units~\cite{cheng2025pipethreader}.
Mirage unifies transformations at the kernel, thread-block and thread levels in a search for efficient tensor programs~\cite{wu2025mirage}.
Together, these systems show that both the computation's decomposition and its mapping to hardware matter.

Persistent megakernels execute tasks from multiple operators within a single kernel launch.
For Llama decoding, Spector \etal precompute an instruction sequence for each SM~\cite{spector2025nobubbles}.
MPK compiles programs into SM-level task graphs and executes them with an in-kernel runtime, enabling cross-operator pipelining~\cite{cheng2026mpk}.
It also specializes task graphs for different workloads and combines ahead-of-time dispatch with runtime scheduling.
Event Tensor represents dependencies between tiles and supports static and dynamic scheduling~\cite{jin2026eventtensor}.
Ada-MK searches a task graph offline to select an execution path for a fixed LLM deployment~\cite{dong2026adamk}.
\sys uses what a robot loop fixes before it starts: it rewrites the task graph of a causal world model and plans every shape for each SM count.

FlashDreams serves real-time video world models with \texttt{torch.compile}, CUDA graphs and fused attention kernels~\cite{flashdreams}.
Reflex schedules sessions and reallocates GPUs across streams to sustain playback~\cite{jiang2026reflex}.
Clockwork makes DNN serving predictable by fixing execution choices ahead of time~\cite{gujarati2020clockwork}.
Chatterjee \etal simulate tile and event graphs to choose fusion boundaries that minimize time to first output~\cite{chatterjee2026onemegakernel}.
\sys predicts the latency of one known task program across SM counts, the quantity a robot loop sharing its GPU with a policy needs.

\section{Problem Setting}
\label{sec:workload}

\paragraph{\Jian{Inference workflow}}
We consider action-conditioned diffusion transformers~\cite{peebles2023dit} that generate video causally in short chunks~\cite{chen2024diffusionforcing,yin2025causvid,huang2025selfforcing}.
\Jian{Conditioned on actions and cached visual history, the model refines noisy latents over $S$ denoising \emph{forwards}, each a single pass through the transformer. A decoder converts the latents into video frames.
A \emph{cache commit} evaluates the completed chunk at noise level $t{=}0$ and stores its keys and values (KV) in a bounded history window~\cite{xiao2024streamingllm}.
For a fixed chunk size, the number of queries per denoising step stays constant. Each query attends to more keys as the cache grows, so the cost of attention rises until the window fills.
The rollout configuration determines each forward's tensor shapes and attention ranges in advance (\cref{fig:overview}a), enabling ahead-of-time scheduling.}

\paragraph{\Jian{Latency and resource requirements}}
\Jian{\emph{Response latency} runs from an action's arrival to the first decoded observation (\cref{fig:latency}b).}
\rev{For a periodic stream, \emph{delivery latency} runs from the scheduled release of a chunk to the delivery of its last frame.
At $r$ FPS, a chunk of $F$ frames per camera must arrive within the chunk period $D=F/r$ seconds. Adding cameras increases the number of visual tokens per chunk without extending the deadline.}
\Jian{The cache commit can follow frame delivery, but its work still affects when the next chunk can start.}

\Jian{An allocation of $W$ SMs applies either to denoising and cache updates or to the full pipeline, including decoding; we specify the scope for each result.
Our goal is to reduce response latency at a given $W$ and find the smallest budget that sustains the target frame rate.}

\section{\sys Overview}
\label{sec:overview}

\paragraph{Building the program}
\rev{A \emph{forward variant} is a denoising step, a cache commit or a step merged with a commit. Queries sharing a visible key range form an \emph{attention group}. For each shape and variant, \sys rewrites the task graph (\cref{sec:task}), partitions attention and builds worker queues for each SM count $W$ (\cref{sec:sched}). Replay estimates denoising time. Adding the remaining pipeline costs lets us test each $W$ against the chunk period (\cref{sec:predict}).}

\paragraph{Executing a forward}
\rev{The engine looks up the GPU program by shape, variant and $W$ (\cref{fig:overview}b). On H100, one cooperative launch with 256 threads per SM runs a forward or, for \uranus, a chunk. On RTX~6000~Ada we launch each block separately. Counters track dependencies per 64 rows so a worker can start the next layer as soon as its inputs arrive. A CUDA graph captures input staging, the launch and the output head.}

\begin{figure}[!t]
  \centering
  \includegraphics[width=\columnwidth]{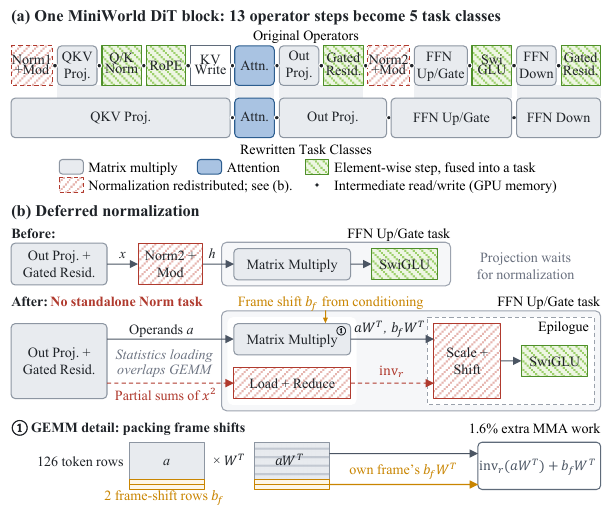}
  \caption{\Jian{\textbf{Task graph rewriting.} (a) \sys maps 13 operator steps in a \mw block to five task classes. (b) The projection runs while partial sums load. Its epilogue applies $\mathrm{inv}_r$ and adds $b_fW^\top$, removing the standalone normalization task. Timings are schematic.}}
  \label{fig:fusion}
\end{figure}

\begin{samepage}
\section{Rewriting the Denoising Task Graph}
\label{sec:task}

A task is what a worker runs without waiting: a GEMM tile with its epilogue, an attention piece over a key range, a row operation, or a slice of a GEMV.
Task boundaries bound what any schedule can overlap, because a consumer cannot start before its producers signal, however well the tasks are placed.
\sys therefore rewrites the task graph of a DiT block so that the remaining waits are the ones the data requires (\cref{fig:fusion}a).
\par\end{samepage}

\subsection{Deferring normalization}
\label{sec:algnorm}

In \mw, normalizing one residual row before QKV or the FFN requires values from twelve producer tiles, so a normalization task waits for the slowest of them and adds a dependency hop. \sys removes this task. Each producer writes a scaled operand and a partial sum of squares. The consumer fetches those sums while multiplying the operand on the tensor cores, then applies the row scale in its epilogue (\cref{fig:fusion}b). Extra operand rows let the same multiplication compute the frame-dependent shift.

For token row $r$ of frame $f$, RMSNorm~\cite{zhang2019rmsnorm} followed by frame modulation and projection gives
\begin{align}
  h_r W^\top &= \big(\mathrm{inv}_r\,x_r\odot w\odot(1{+}s_f)+b_f\big)W^\top \nonumber\\
             &= \mathrm{inv}_r\,(a_r W^\top)+b_f W^\top,
  \label{eq:algnorm}
\end{align}
where $a_r=x_r\odot w\odot(1{+}s_f)$ and $\mathrm{inv}_r=(\|x_r\|^2/d+\epsilon)^{-1/2}$ for hidden width $d$. FlashNorm and CODA~\cite{graef2024flashnorm,guo2026coda} use the same scalar reordering. Here the producer applies $s_f$ once it is ready and writes the sum of squares of its 128 columns. The consumer uses \texttt{cp.async} to load the partial sums during its main loop and combines them to obtain $\mathrm{inv}_r$.

For shapes with at least 126 tokens per frame, 126 consecutive token rows span at most two frames. The H100 implementation packs their shifts $b_f$ into the two remaining rows of a 128-row operand block. Each token row then takes its own frame's $b_f W^\top$ in the epilogue, at 1.6\% extra MMA work.

\subsection{Conditioning as schedulable tasks}
\label{sec:levels}

A frame's AdaLN modulation depends on its action and denoising timestep, and all tokens of the frame share it.
Within a forward, \sys computes these modulations as GEMV tasks that can run alongside independent work.
On \mw, all actions and timesteps for a chunk are known when the chunk starts. \sys can therefore batch the frame--timestep pairs into one conditioning pass and let each forward read its entries from a table.
The shifts become the extra operand rows of \cref{sec:algnorm}, the scales enter the producer epilogues that write $a$, and the gates enter the epilogues of the output projections.
Low-rank modulations needed only by later layers fill idle workers instead of delaying the first layer.
Values fixed for the session are computed once at setup: the text's cross-attention keys and values and, for \uranus, whose modulations depend only on the timestep, the embeddings, modulations and update gates of the fixed schedule, which are read from a table instead of recomputed in every forward.

\subsection{Fused tasks}
\label{sec:fusion}

QKV is cut into 128-column tiles, each holding one head's queries, keys or values (\cref{fig:fusion}a), so the epilogue applies per-head q/k RMSNorm and RoPE and writes keys and values into the cache; where q and k are normalized over all heads (Wan), the reduction becomes a row task.
As in CODA~\cite{guo2026coda}, SwiGLU's~\cite{shazeer2020glu} gate and up rows are interleaved so that one tile's epilogue computes $\mathrm{silu}(g)\odot u$, and output projections apply the gated residual $x \mathrel{+}= g_f \odot y$ in their epilogue.
Attention tasks follow FlashAttention-3~\cite{shah2024flashattention3}.

\section{Whole-Forward Static Scheduling}
\label{sec:sched}

Let $P$ specify the attention cuts and the worker for each piece. A feasible schedule $(P,Q)\in\mathcal F_W$ uses $W$ queues $Q$ to execute each task $v\in V(P)$ once, respecting assignments and dependencies.
Given task completion times $C_v$, the objective is to minimize the \emph{makespan} of the entire forward,
\begin{equation}
  \min_{(P,Q)\in\mathcal F_W}\ \max_{v\in V(P)} C_v(P,Q).
  \label{eq:makespan}
\end{equation}
\rev{Our heuristic balances attention first, then schedules other tasks around the pinned pieces (\cref{fig:placement}, \mbox{Algorithm~\ref{alg:placement}}).}

\subsection{Placing the cache commit}
\label{sec:commit}

\rev{Decoding before the cache commit returns the first observation sooner. Given the next action, we can merge chunk $k$'s commit with the first denoising step of chunk $k{+}1$. With a four-chunk window, the commit reads chunks $k{-}4$ through $k{-}1$ and the next step reads $k{-}3$ through $k$.}
On \uranus the program also includes patch embedding, conditioning, the output head and Euler updates.

\subsection{Partitioning attention}
\label{sec:attn}

Splitting the key range of a head and query block lets idle workers share the work~\cite{dao2023flashdecoding}. Each piece stores a partial output and its log-sum-exp. The last piece merges the partials in a fixed order and signals the output projection.

\begin{figure*}[t]
\linespread{1.08}
\begin{minipage}[t]{\columnwidth}
  \vspace{0pt}
  \centering
  \includegraphics[width=\columnwidth]{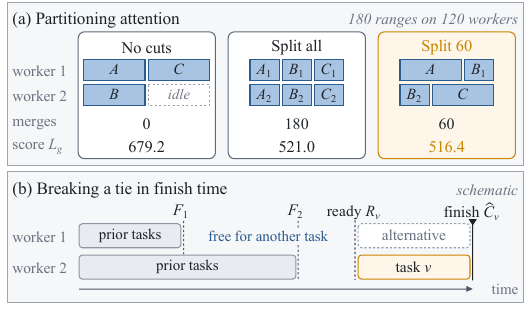}
  \caption{\rev{\textbf{Scheduling.} (a) Two workers illustrate cuts of ranges A, B and C. Merge counts and scores (\cref{eq:cut}) cover all 120 workers. Splitting 60 of the 180 ranges achieves nearly the same load balance as splitting all of them, with 120 fewer merges. (b) Both workers can start task $v$ when its inputs arrive at $R_v$. Assigning it to worker 2 leaves a longer interval on worker 1 for independent work without delaying $v$.}}
  \label{fig:placement}
\end{minipage}\hfill
\begin{minipage}[t]{\columnwidth}
  \vspace{0pt}
  \setlength{\intextsep}{0pt}
  \begin{algorithm}[H]
  \caption{Planning one forward for $W$ workers}
  \label{alg:placement}
  \small
  \begin{algorithmic}[1]
  \Require Forward variant, $W$ workers, cost parameters
  \Ensure Ordered queues $Q_1,\ldots,Q_W$
  \For{each attention group $g$}
    \State Pin the pieces of the candidate minimizing \cref{eq:cut}.
  \EndFor
  \State Build the task graph with these pieces and costs $d_v$.
  \For{each distinct graph segment}
    \State Set $F_w\gets 0$ and $q_w\gets[\,]$ for all workers.
    \For{each task $v$ in topological order}
      \State $R_v\gets$ latest local input ready time, or $0$ if none
      \State $A_v\gets\{j\}$ if pinned to $j$, else $\{1,\ldots,W\}$
      \State $w\gets\arg\min_{j\in A_v}\big(\max(F_j,R_v),-F_j\big)$
      \State Append $v$ to $q_w$ and set $F_w\gets\widehat C_v(w)$.
      \State Record $F_w$ for each counter signaled by $v$.
    \EndFor
  \EndFor
  \State Concatenate segment queues in forward order into $Q_w$.
  \State \Return $Q_1,\ldots,Q_W$
  \end{algorithmic}
  \end{algorithm}
\end{minipage}
\end{figure*}

For a partition $P_g$ of group $g$, let $P_{g,w}$ be worker $w$'s pieces. Piece $p$ spans $b_p$ key blocks, with $s_p=1$ if its range is split and $0$ otherwise. The score combines the peak worker load with the cost of one merge if any range is split.
\begin{align}
  \ell_p &= b_p+\alpha+\beta s_p, \nonumber\\
  L_g(P_g) &= \max_w \sum_{p\in P_{g,w}}\ell_p
              + \gamma\max_{p\in P_g}s_p .
  \label{eq:cut}
\end{align}
Splitting helps when the work saved on the busiest worker outweighs extra setup $\alpha$, partial writes and signals $\beta$, and a merge $\gamma$ on the critical path. In units of 128-key blocks, H100 timings give $(\alpha,\beta,\gamma)=(1.6,2.0,3.2)$.

For merged commits, we divide workers between groups in proportion to the product of query blocks and visible keys. Within each group we try uniform splits into one to eight pieces per range, assigning each piece to the least-loaded worker. We also fill workers to a common target, cutting only where a range crosses a worker boundary. We pin the pieces of the lowest-scoring candidate to their assigned workers.

\paragraph{Why the cuts depend on $W$}
\rev{A full-window layer of three-camera \mw has 180 ranges of 338 key blocks each. At 120 workers, splitting 60 ranges gives each worker one full range and about half of another (\cref{fig:placement}a). The 132-worker plan splits 120 ranges. Reusing its 300 pieces on 120 workers forces some to process a third piece. Across smaller budgets, reuse raises median chunk busy time by 31--73\% (\cref{fig:replanning}).}

\subsection{Ordered worker queues}
\label{sec:queues}

To compare tasks across operators, we express their costs in equivalent multiply-accumulates. A GEMM tile performs $N_v$ multiply-accumulates, a GEMV slice reads $B_v$ weight bytes and an attention piece has load $\ell_p$ from \cref{eq:cut}.
\begin{equation}
  d_v =
  \begin{cases}
    \lambda_v N_v & \text{GEMM tile},\\
    \lambda_v(a+bB_v) & \text{GEMV slice},\\
    c\,\ell_p & \text{attention piece}.
  \end{cases}
  \label{eq:taskcost}
\end{equation}
For \mw on the H100, $a=1.8\times10^6$, $b=180$ per byte and $c=2^{23}$ per block for 128 query rows. The multiplier $\lambda_v$ is kernel-specific, e.g., 1 for QKV tiles and 1.15 for output projection tiles. Row operations have fixed costs per shape. These weights guide placement. Replay uses measured durations (\cref{sec:predict}).

We use list scheduling~\cite{graham1969bounds} in graph construction order. A counter with target $h$ is ready at its $h$th signal. Given the latest input ready time $R_v$ and worker availability $F_w$, the estimated finish time is
\begin{equation}
  \widehat C_v(w)=\max(F_w,R_v)+d_v .
  \label{eq:finish}
\end{equation}
\rev{We choose the eligible worker with the earliest finish. Ties favor the most recently freed worker, preserving earlier slots for independent tasks (\cref{fig:placement}b).} Repeated segments reuse local queues. Counters enforce dependencies across segments at run time.

\section{Execution-Time Prediction and SM Selection}
\label{sec:predict}

\paragraph{Replaying the schedule}
\sys estimates GPU execution time by replaying the queues from \mbox{Algorithm~\ref{alg:placement}} with task durations measured in a full-GPU capture under sustained load. A task starts once its worker is free and its input counters are ready, accounting for counter and dispatch overhead. For attention pieces whose cuts change with $W$, replay converts key-block and per-piece costs to time using the capture. Replaying the programs that perform a chunk's denoising steps and cache update gives their combined GPU time $\hat\tau(W)$.

\paragraph{Hardware calibration}
With fewer active SMs, a power-capped GPU can run at a higher clock frequency $f$. We scale task durations by $1/f$. We anchor the power model at the full-GPU operating point and model power as proportional to $f$ below the voltage knee and $f^3$ above it. We fit the knee on a separate workload.

With fewer SMs sharing memory bandwidth, each SM can transfer more bytes per cycle. For a GEMM, GEMV, attention or normalization task of arithmetic intensity $I$ (FLOPs per byte), we multiply its clock-adjusted duration on the H100 by
\[
  r(I,W)=\left(\frac{1+(x_W/I)^p}{1+(x_{132}/I)^p}\right)^{1/p}.
\]
Here $x_W=\max(x_{\min},x_{132}W/132)$. The correction approaches one for compute-bound tasks. We fit $x_{\min}$, $x_{132}$ and $p$ on traces from other models.

\paragraph{Selecting the SM count}
The steady-state busy time per chunk is the interval between successive chunk starts when actions are always available. It includes work after frame delivery, such as the cache commit.
When only the denoiser is restricted to $W$ SMs, we estimate this interval $\hat B(W)$ by adding to $\hat\tau(W)$ the remaining pipeline time measured on the full GPU, including decoding. When the whole pipeline uses $W$ SMs, a wave model scales each decoder kernel's full-GPU time by the ratio of thread-block waves at $W$ and at full capacity. We apply the same hardware calibration and add the remaining overhead measured on the full GPU.

For chunk period $D$ and candidate SM counts $\mathcal W$, \sys proposes the smallest allocation predicted to meet the period with margin $m$,
\begin{equation}
  W^\star=\min\{W\in\mathcal W:(1+m)\hat B(W)\le D\}.
  \label{eq:select}
\end{equation}
For each model and GPU, we set $m$ to the largest absolute relative error in denoising time over the SM counts used to calibrate the margin. For the whole pipeline we use the larger of the denoising and decoder margins. If no allocation fits the period, the rule returns no candidate. We test delivery on a ten-minute frame clock and measure action-to-first-observation latency separately.

\section{Evaluation}
\label{sec:exp}

\subsection[Experimental setup and inference latency]{\rev{Experimental setup and inference latency}}
\rev{We evaluate \sys on our in-house \mw, \uranus~\cite{uranus2026,wan2025} and \dojo~\cite{gao2026dreamdojo,cosmospredict25}.
We compare against \texttt{torch.compile} with max-autotune and the released eager implementations.
We report median GPU times on an H100 SXM. For \uranus, the chunk time is four times the median denoising step time plus the median cache update time. We measure frame delivery and rollout duration on the host.}

\begin{table}[t]
  \centering
  \footnotesize
  \caption{\rev{H100 denoising and cache updates (ms), excluding video decoding. Speedup is relative to \texttt{torch.compile} with max-autotune and CUDA graphs (\dojo without graphs).}}
  \label{tab:main}
  \setlength{\tabcolsep}{2.5pt}
  \begin{tabular*}{\columnwidth}{@{\extracolsep{\fill}}llrrrr@{}}
    \toprule
    Model & Unit & Eager & Compile & \sys & Speedup \\
    \midrule
    \mw & chunk & 162.4 & 29.3 & \textbf{21.5} & 1.37$\times$ \\
    \uranus & chunk & 315.7 & 150.1 & \textbf{115.3} & 1.30$\times$ \\
    \dojo & window & 519.5 & 147.9 & \textbf{109.5} & 1.35$\times$ \\
    \bottomrule
  \end{tabular*}
\end{table}

\sys speeds up denoising and cache updates by 1.30--1.37$\times$ over \texttt{torch.compile} (\cref{tab:main}).

We measure PSNR against recorded frames. On \mw, \sys and FP32 both score 22.54\,dB. On \uranus, they score 19.53 and 19.47\,dB, respectively.

\subsection{Real-time frame delivery}
\label{sec:delivery}
Three-camera \mw generates eight 240p frames in six denoising steps. From the scheduled time of each action, we measure the time to the first decoded observation and to the last frame of the chunk. A chunk misses its deadline if delivery exceeds one period, including any backlog.

\paragraph{Response and delivery at 25 FPS}
All eight frames are due within 320\ms. We run each engine for ten minutes on the full H100. Both engines decode the first latent ahead of the rest and update the cache after decoding.

\begin{table}[ht]
  \centering\footnotesize
  \caption{Three-camera delivery at 25\,FPS on the full H100. Misses count all chunks. Latencies (ms) include queueing and are measured with a full history window.}
  \label{tab:delivery}
  \setlength{\tabcolsep}{2pt}
  \begin{tabular*}{\columnwidth}{@{\extracolsep{\fill}}lrcrr@{}}
    \toprule
    \multirow{2}{*}{Engine} & \multirow{2}{*}{Misses / chunks} & First observation & \multicolumn{2}{c}{Last frame}\\
    \cmidrule(lr){3-3}\cmidrule(l){4-5}
    & & p50 & p50 & p99\\
    \midrule
    \texttt{torch.compile} & 816 / 1,584 & 1,812.3 & 1,819.8 & 2,308.0\\
    \sys & 0 / 1,881 & 224.7 & 231.9 & 233.8\\
    \bottomrule
  \end{tabular*}
\end{table}

\sys delivered all 1,881 chunks on time across 57 sessions (\cref{tab:delivery}). For the 513 chunks with a full history window, the first observation arrived in 224.7\ms at the median and 226.6\ms at p99. Even the slowest delivery finished 85.8\ms before its deadline. With \texttt{torch.compile}, unfinished chunks delayed subsequent ones, so the simulator completed fewer chunks in the same ten minutes.

We repeat the 25\,FPS test with 120 and 112 SMs for the full pipeline. After replanning for each allocation, \sys meets every deadline in both ten-minute runs. At 112 SMs, full-window p99 busy time is 315.38\ms.

For single-camera \mw, the full pipeline meets all 1,368 steady-state deadlines on 16 SMs. Only the first chunk of each session is late. At 24 SMs, all 1,914 chunks arrive on time even with a policy on the same GPU (Appendix~\ref{app:sharing}).

\paragraph{GPU requirements at 15 FPS}
We vary the full pipeline's allocation in steps of eight SMs. We require p99 busy time within the 533\ms period and no missed deadlines in ten minutes.
The smallest tested allocations that meet both criteria are 56 SMs for \sys and 96 for \texttt{torch.compile}, a 42\% reduction (\cref{fig:teaser}b). At 56 SMs, \sys delivers all 1,155 chunks on time with a p99 busy time of 506.2\ms. Reducing either allocation by eight SMs causes every full-window chunk to miss its deadline.

\paragraph{Commit placement}
On \mw and \uranus, merging the cache commit into the next step reduces busy time per chunk by 2.4\% and 2.1\%, respectively. For interactive use, committing after decoding reduces delivery latency by 6.7\% and 8.2\%, respectively. On three-camera \mw, this placement returns the first observation earliest at every feasible SM count tested.

\subsection[Closed-loop robot policy evaluation]{\rev{Closed-loop robot policy evaluation}}
\label{sec:closed-loop}
We measure the throughput and repeatability of closed-loop trials with the openpi $\pi_{0.5}$ policy~\cite{openpi} in \uranus on DROID scenes~\cite{khazatsky2024droid}.
At each step, \uranus takes six joint-position actions and generates four frames per camera. The policy uses the final external and wrist views to choose its next actions (\cref{fig:latency}a). A rollout spans 38 steps of 0.4\,s each.

\paragraph{\rev{Evaluation throughput}}
With $\pi_{0.5}$ and \uranus on one H100, we run ten scenes twice per engine and report throughput over the last nine rollouts of each round. \sys and \texttt{torch.compile} (max-autotune without CUDA graphs) share the same TensorRT VAE decoder. Eager uses the released decoder.

\begin{table}[t]
  \centering\footnotesize
  \caption{\rev{Closed-loop $\pi_{0.5}$ evaluation on one H100. Step times give p50 and p90 over steps 2--38. Throughput uses the median time for all 38 steps. Exact repeats match every frame and action.}}
  \label{tab:closed-loop}
  \setlength{\tabcolsep}{2pt}
  \rev{%
  \begin{tabular*}{\columnwidth}{@{\extracolsep{\fill}}lrrrr@{}}
    \toprule
    Engine & Step (ms) & Rollout (s) & Rollouts/h & Exact repeats\\
    \midrule
    Released eager & 629.5 / 668.1 & 24.74 & 145 & ---\\
    \texttt{torch.compile} & 457.9 / 462.9 & 18.17 & 198 & 0/50\\
    \sys & \textbf{349.6 / 361.1} & \textbf{14.08} & \textbf{256} & \textbf{50/50}\\
    \bottomrule
  \end{tabular*}%
  }
\end{table}

With \sys, 15.2\,s of simulated interaction takes 14.08\,s, down from 18.17\,s with \texttt{torch.compile}, a $1.29\times$ end-to-end speedup (\cref{tab:closed-loop}).
All 18 timed rollouts finish faster than real time. Throughput rises from 198 to 256 rollouts per GPU-hour.

\begin{figure}[ht]
  \centering
  \includegraphics[width=\columnwidth]{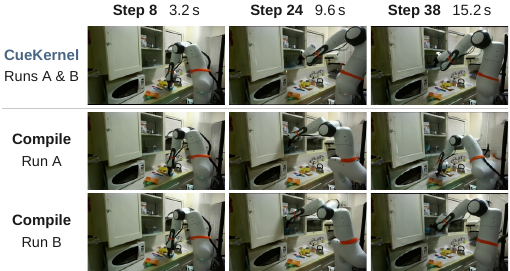}
  \caption{\textbf{Repeating a closed-loop trial.} The policy must put the blue bowl on the bottom shelf of the open cabinet. Columns show simulated external views at three steps. Runs A and B use separate processes with matched seeds. The two \sys runs are identical and share one row.}
  \label{fig:repeatability}
\end{figure}

\paragraph{Reproducing a trial}
We run each of the 50 scenes twice with \sys and twice with \texttt{torch.compile}. Each pair starts in separate processes with the same initial observation, instruction and world-model seed. We use deterministic policy operations and fix the policy noise at each step. We compare all 456 generated frames across three cameras and all 228 actions used in each rollout.

With a warm \texttt{torch.compile} cache, the first six actions match in all 50 pairs, but the first set of generated frames differs in every pair.
Once the policy sees these frames, its actions differ in all 50 pairs at step 2.
For each pair we take the largest absolute difference in commanded joint angle across seven joints and six actions per step. The median across scenes grows from 0.0024\,rad at step 2 to 0.64\,rad at step 38.
In the two \texttt{torch.compile} runs in \cref{fig:repeatability}, the gripper ends near the counter in run A and inside the cabinet in run B.

\sys reproduces every frame and action bit for bit in all 50 pairs. This lets a researcher rerun a trial and inspect the observations that led to a particular grasp, even several decisions into the rollout.

\subsection{Graph rewriting and static scheduling}
\label{sec:ablation}

\begin{table}[ht]
  \centering\footnotesize
  \caption{\rev{\mw ablations measured together on one H100. We time a full-window forward and a 257-frame session. $\Delta$ is the change in session time relative to the default configuration.}}
  \label{tab:ablation}
  \setlength{\tabcolsep}{2pt}
  \rev{%
  \begin{tabular*}{\columnwidth}{@{\extracolsep{\fill}}lrrr@{}}
    \toprule
    Configuration & Forward (ms) & Session (s) & $\Delta$\\
    \midrule
    Default reference & 5.240 & 0.830 & --- \\
    Separate normalization & 5.423 & 0.859 & $+3.5\%$ \\
    PyTorch SDPA between launches & 6.693 & 1.055 & $+27.1\%$ \\
    Shared task queue & 6.047 & 0.892 & $+7.4\%$ \\
    Separate cache commit & --- & 0.876 & $+5.5\%$ \\
    One launch per block & 5.364 & 0.851 & $+2.5\%$ \\
    \midrule
    Full system & \textbf{4.489} & \textbf{0.701} & $\mathbf{-15.6\%}$ \\
    \bottomrule
  \end{tabular*}%
  }
\end{table}

The full system reduces \mw session time by 15.6\% relative to the default tiling and per-forward conditioning (\cref{tab:ablation}).

\paragraph{Rewriting the block}
\rev{Deferring the RMS factor eliminates separate tasks for 55 of the 57 normalization operations in \mw. With the same scheduler, full-window forward time falls from 5.423 to 5.240\ms (\cref{tab:ablation}). A separate trace shows that dependency wait per SM falls from 806 to 656\us.}

\rev{With CUDA graphs disabled in both runs, moving input embedding and frame conditioning from the PyTorch prologue into the task graph reduces forward time from 5.415 to 5.230\ms.}
\rev{Relative to computing conditioning in each forward, batching it once per chunk (\cref{sec:levels}) shortens the session by 4.9\% on the H100 and by 1.5--1.7\% on the RTX~6000~Ada with bitwise-equal latents.}

\paragraph{Assigning tasks to workers}
To separate the effects of task order and worker assignment, we run a second full-window \mw experiment.
We give a shared queue the same tasks in either graph construction order or the order of their planned start times.
The two orders yield nearly identical forward times (6.029 and 6.031\ms). Both take 15.5\% longer than the 5.221\ms with fixed worker assignments (\cref{alg:placement}).

With the BF16 kernels fixed on H100, tuning the queues and synchronization reduces median latency for a 600-token full-window forward by 7.25\%. Tuning schedules for all 27 recurring shapes reduces median DiT session time by 6.79\% across 24 paired trials.

\begin{figure}[t]
  \centering
  \includegraphics[width=.85\columnwidth]{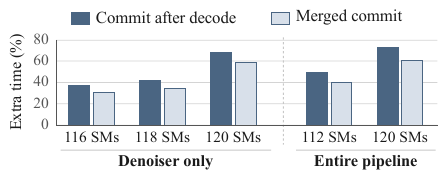}
  \caption{\textbf{Cost of reusing 132-worker attention cuts.} Bars show the increase in median busy time per full-window chunk over replanning at each SM count on three-camera \mw.}
  \label{fig:replanning}
\end{figure}

\paragraph{Replanning attention for fewer SMs}
On three-camera \mw, we rebuild the queues at each reduced SM count. We either repartition attention for that count or retain the 132-worker cuts and reassign each piece to the least-loaded worker.
Across ten paired tests, retaining the cuts raises median busy time per full-window chunk by 31--73\% (\cref{fig:replanning}). The medians rise from 276--316\ms to 406--476\ms, crossing the 320\ms period in every pair.

\subsection{Execution-time prediction}
\label{sec:prediction-eval}

\paragraph{Prediction accuracy}
We test seven H100 workloads covering \mw at startup and with a full window, two-camera \mw, three-camera \mw at 240p and 480p, \uranus and \dojo.
We selected the arithmetic-intensity calibration in \cref{sec:predict} after comparing calibration schemes on these workloads. Both predictors use this calibration and the same 132-SM \sys trace. For $n$ tasks at one dependency level, the wave model scales time by $\lceil n/W\rceil/\lceil n/132\rceil$ and sums the estimates across levels. Replay follows the queues planned for $W$ SMs, accounting for changes in attention cuts and overlap between levels.

\begin{figure}[t]
  \centering
  \includegraphics[width=.85\columnwidth]{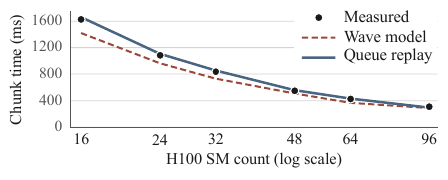}
  \caption{\textbf{Three-camera \mw at 240p.} Predicted and measured GPU time for denoising and updating the cache for one chunk on the H100.}
  \label{fig:prediction}
\end{figure}

For each workload we take the largest absolute relative error over six held-out SM counts (16, 24, 32, 48, 64 and 96).
Across the seven workloads, replay reduces the mean of these errors from 14.2\% to 7.7\%, a 45.9\% relative reduction.
On three-camera \mw, replay is more accurate at all six counts and reduces the worst-case error from 14.0\% to 4.0\% (\cref{fig:prediction}).
At 64 SMs a chunk takes 424\ms. Replay predicts 428\ms and the wave model predicts 365\ms.
Appendix~\ref{app:transfer} evaluates transfer across GPUs.

\paragraph{Comparing schedules at the same SM count}
Can replay predict when adding SMs will slow down a chunk? We revisit the two attention partitioning strategies in \cref{fig:replanning} for a fixed input shape. At each allocation we rebuild the queues, either retaining the 132-SM cuts or repartitioning attention. Both predictions use the same 132-SM trace as \cref{fig:prediction}.

\begin{table}[t]
  \centering\footnotesize
  \caption{Three-camera \mw at 240p on an H100. Times (ms) cover six denoising steps and one cache update. The wave estimate applies to both schedules.}
  \label{tab:partition-replay}
  \setlength{\tabcolsep}{2pt}
  \begin{tabular*}{\columnwidth}{@{\extracolsep{\fill}}lrrrrr@{}}
    \toprule
    \multirow{2}{*}{SMs} & \multicolumn{2}{c}{Reuse 132-SM cuts} & \multicolumn{2}{c}{Repartition} & \multirow{2}{*}{Wave} \\
    \cmidrule(lr){2-3}\cmidrule(lr){4-5}
    & Measured & Replay & Measured & Replay & \\
    \midrule
    112 & 391.4 & 384.9 & 289.2 & 273.6 & 240.1 \\
    116 & 378.0 & 375.2 & 283.3 & 268.9 & 236.6 \\
    118 & 395.3 & 398.8 & 276.5 & 268.4 & 238.8 \\
    120 & 446.2 & 452.8 & 256.6 & 256.4 & 237.8 \\
    \bottomrule
  \end{tabular*}
\end{table}

Increasing the allocation from 112 to 120 SMs raises measured GPU time by 14.0\% with the original cuts and lowers it by 11.3\% with replanning (\cref{tab:partition-replay}). Replay predicts both trends and identifies the faster schedule at all four allocations. Its mean absolute relative error across the eight measurements is 2.3\%.

The worker traces show why repartitioning matters. In one forward on 120 SMs, replanning reduces the average time spent executing tasks per worker by just 1.0\ms, yet the busiest worker's time falls from 61.3 to 35.8\ms.

At 25\,FPS, each chunk has a 320\ms budget. With the original cuts, denoising and cache updates alone exceed this budget at every allocation. Replanning leaves 31--63\ms per chunk for decoding and other work. Replay correctly predicts all four overruns. The wave model uses the same task counts for both schedules and predicts that all eight cases fit within the period.

\paragraph{Selecting a denoiser budget}
We set each model's margin from the six SM counts above and check the resulting budgets against ten-minute runs with the decoder on the full GPU.
For single-camera \mw with the default schedule, \cref{eq:select} selects 12 SMs. After tuning, eight SMs suffice. At this allocation, p99 busy time is 300.7\ms and all 1,914 chunks arrive within the 320\ms period.

For \uranus at 56 SMs, the 5.4\% margin raises the predicted busy time from 389.1 to 410.3\ms, above the 400\ms period. At 60 SMs the adjusted estimate falls to 389.2\ms.
At 56 SMs, 35 of 1,500 chunks miss their deadlines, including four in steady state. At 60 SMs, all 1,500 arrive on time.
With its 16.7\% error margin, the wave model predicts 435.3\ms at 60 SMs and would rule out this feasible allocation.

\section{Limitations and Conclusion}
\label{sec:conclusion}

\rev{\sys serves one request at a time. All three model families use the same runtime and scheduler, but each new block structure requires custom tasks.
We verify candidate SM budgets on the full pipeline because decoding and host processing also affect delivery deadlines.}

\rev{\sys plans denoising passes ahead of time and replays their schedules to estimate GPU requirements.
On an H100, \sys speeds up denoising and cache updates by 1.30--1.37$\times$ over \texttt{torch.compile} across three world-model families.
It sustains 15\,FPS on three-camera \mw with 42\% fewer SMs, freeing GPU capacity for the policy.}

\rev{With $\pi_{0.5}$ and \uranus, \sys completes all 18 timed rollouts faster than real time and reproduces all 50 rollouts bit for bit with matched seeds.
Researchers can run more trials per GPU-hour and revisit a failure with the same observations and actions.}


\clearpage
\bibliographystyle{IEEEtran}
\bibliography{refs}

\clearpage
\useRomanappendicesfalse
\appendices

\section{GPU sharing with a robot policy}
\label{app:sharing}
We run $\pi_{0.5}$ and the world model on one H100 with CUDA MPS. A green context limits the world model to $W$ SMs.
The policy processes one of 16 recorded DROID observations at a random offset in each chunk period.

On 24 SMs, single-camera \mw meets all 1,914 deadlines in ten minutes. Its p99 busy time is 245\ms and the policy round trip takes 150\ms at p99.
On 88 SMs, \uranus misses 0 and 10 of 1,440 steady-state deadlines in two ten-minute runs at 10\,FPS. The corresponding p99 busy times are 463 and 378\ms, and policy round trips take 266 and 268\ms at p99.

\section{Calibration transfer to Blackwell}
\label{app:transfer}
We scale task durations measured on an RTX~6000~Ada by per-SM throughput and estimated clock rates, then replay \mw schedules for a 300\,W RTX~PRO~6000 Blackwell Max-Q.
Across eight allocations from 16 to 188 SMs, the median absolute relative error in forward time is 2.5\% with a full history window and 5.6\% at startup.

\end{document}